\documentclass{article}
\PassOptionsToPackage{numbers,sort&compress}{natbib}
\usepackage[letterpaper,textwidth=5.5in,textheight=9in,left=1.5in,top=1in,headheight=12pt,headsep=25pt,footskip=30pt]{geometry}
\usepackage{mathptmx}
\usepackage[scaled=.92]{helvet}
\usepackage{natbib}
\AtBeginDocument{\fontsize{10}{11}\selectfont\setlength{\parindent}{0pt}\setlength{\parskip}{5.5pt}}
\makeatletter
\renewcommand{\section}{\@startsection{section}{1}{0pt}{-2ex plus -.5ex minus -.2ex}{1.5ex plus .3ex minus .2ex}{\large\bfseries\raggedright}}
\renewcommand{\subsection}{\@startsection{subsection}{2}{0pt}{-1.8ex plus -.5ex minus -.2ex}{.8ex plus .2ex}{\normalsize\bfseries\raggedright}}
\renewcommand{\@maketitle}{\vbox{\hsize\textwidth\linewidth\hsize\vskip .1in\hrule height 4pt\vskip .25in\vskip -\parskip
  \centering{\LARGE\bfseries\@title\par}\vskip .29in\vskip -\parskip\hrule height 1pt\vskip .09in
  {\bfseries\@author\par}\vskip .3in minus .1in}}
\renewcommand{\maketitle}{\thispagestyle{empty}\@maketitle\begingroup\renewcommand{\thefootnote}{}\footnotetext{Preprint. Work in progress.}\endgroup}
\renewenvironment{abstract}{\vskip .075in\centerline{\large\bfseries Abstract}\vspace{.5ex}\begin{quote}}{\par\end{quote}\vskip 1ex}
\makeatother

\usepackage[utf8]{inputenc}
\usepackage[T1]{fontenc}
\usepackage{textcomp,amsmath,amsfonts,array,booktabs,longtable,graphicx,microtype,url}
\usepackage[hidelinks]{hyperref}
\usepackage{enumitem}
\setlist[itemize]{leftmargin=1.5em,itemsep=1.5pt,topsep=2pt,parsep=0pt}
\newcommand{\ver}{16}
\newcommand{\codeCommit}{7a3d125}

\newcommand{\backSpeed}{0.17}
\newcommand{\noseShare}{0.55}
\newcommand{\searchFed}{4.7}
\newcommand{\searchNever}{3.1}

\newcommand{\lookedat}{\textbf{Looking at the worm.} A score can reward the wrong movement, so an AI tool, not a person, looked at recordings of version \ver{} from one tuning seed, as outlines in sequence and not as moving film. Of 12 stimulus trials drawn at random, six had been scored as back-ups and six had not. In all 12 the worm moves tail first on average within the scorer's window, one of them barely. The six rejected trials show too little of the backward wave that the scorer also asks for. Across 11 of 12 random back-ups the heading change fits the measured angle. Five of six random worms backed up more often after leaving food than before, a modest effect (appendix~\ref{app:movement}).}

\title{How far the wiring goes: added connections carry most of the inborn behavior in a 302-neuron model of \emph{C. elegans}}

\author{Frank E. Bobe III}

\begin{document}
\maketitle
\begin{abstract}
The roundworm \emph{C. elegans} has 302 neurons and a published wiring map. We ask how much inborn behavior a simulated worm gets from that map. We wired a 302-neuron network from the adult connectome, put it in a two-dimensional body on a simulated plate, and scored it on 20 inborn abilities against marks that we set ourselves. In this model the wiring alone gives almost none of the behavior: the worm gets almost nowhere and meets 1 of the 14 marks we tested. With 42 connections that we added by hand, which we call lines and which supply 79 to 95\% of the drive to the five command cell types, 14 abilities meet their marks on at least 19 of 20 fresh random seeds. The measures averaged over the seeds meet 16 marks. A single seed meets 14 to 16, and 6 seeds meet all 16. The first version of this paper also counted the turn after a back-up, but a fairer test shows that the worm turns about as much without one. These scores belong to a fixed mix of eight closely related parameter sets: one of them, the weakest, did clearly worse alone. The lines do much of this by themselves. With every mapped connection between neurons set to zero, 10 of the 16 abilities still pass on at least four of five seeds, among them most answers to a single stimulus. Four of the ten need no net forward movement. What this worm loses is forward crawling, and with it its speed, proper back-ups and reaching food by smell. Those take the wiring and the lines together. Even with both, the worm crawls about twice as fast as a real one, and signals do not spread through the model as they do in recordings of real worm brains. That agreement is lost as soon as the map is run as a network of our simple neurons, before any line is added. We report a worm that behaves on a simulated plate, not a faithful brain, and make no claim about wiring in general.

\end{abstract}
\section{Introduction}\label{sec:intro}

The adult hermaphrodite of \emph{C. elegans} has 302 neurons, and the connections between them have been mapped~\citep{cook2019}. A wiring diagram is not a controller. It shows which cells can signal to each other, but not the sign of a connection~\citep{fenyves2020}, its strength, the state of the receiving cell, or the signals that move outside synapses~\citep{bentley2016,ripollsanchez2023}. Signals measured in the living brain also differ from what the wiring predicts~\citep{randi2023}. A simulation has to fill these gaps, and how it fills them decides how much of its behavior comes from the map.

Several groups have joined a worm nervous system to a simulated body (table~\ref{tab:models}). Most of this work tests a few behaviors. We ask how many inborn abilities one saved 302-neuron model, a fixed mix of eight related settings, can show at once, each started through the worm's own simulated senses where it has one, and how much of that the wiring supplies.

In our model the answer is: very little by itself. The wired network, with strengths chosen by selection, shows almost none of the abilities. We then added 42 lines by hand between its neurons, and with them the model shows 14 abilities steadily, and its measures averaged over 20 seeds meet 16 of the 20 marks. With every mapped connection between neurons set to zero, the lines and the body still carry 10 of those 16, though four of the ten can be met by drifting. What takes both is the crawl and the abilities that rest on it. Even so, a pulse given to one neuron does not spread through the model as it does through a real worm's brain. The agreement drops as soon as the map runs as a network, before any selection or line. Behavior that looks right and a brain that works right are different results, and we have only the first. Others make the same point: a worm connectome joined to a fly body produced realistic walking~\citep{brunton2026}, and success in simulation does not by itself show biological accuracy~\citep{jiang2026}.

This paper offers:
\begin{itemize}
  \item one saved file of eight related parameter sets, scored on 20 abilities at once, with the failures reported;
  \item a direct measure of what our additions do: the lines removed, the connections zeroed or shuffled, and real neurons removed;
  \item a comparison with recordings of signals in real worm brains, which the model fails, and the step at which it starts to fail;
  \item a test on 20 fresh random seeds, planned before it was run. The seeds change the noise, the plates and small differences between worms, not the tasks.
\end{itemize}

All of this is about one model. We don't claim to be first: other open projects also report many behaviors.

\section{Related work}\label{sec:related}

\textbf{Whole-worm simulations.} Table~\ref{tab:models} sets our model beside others that join a worm nervous system to a body. The numbers of behaviors are not a ranking, because each project tests in its own way. OpenWorm set out an open modular engine that joins neuron models to a soft body in fluid~\citep{szigeti2014,sarma2018}, and its c302 tool builds network models at several levels of detail~\citep{gleeson2018}.

\begin{table}[b!]
\caption{Models that join a worm nervous system to a body, as their own reports describe them.}\label{tab:models}
\centering\footnotesize\setlength{\tabcolsep}{3pt}
\begin{tabular}{@{}>{\raggedright\arraybackslash}p{1.1in}>{\raggedright\arraybackslash}p{0.85in}>{\raggedright\arraybackslash}p{1.5in}>{\raggedright\arraybackslash}p{1.8in}@{}}
\toprule
Model & Neurons & Behaviors reported & Where its settings come from \\
\midrule
Izquierdo and Beer~\citep{izquierdo2013} & Small salt circuit & Steering to salt & Parameters evolved, many solutions \\
Chen et al.~\citep{chen2023} & Connectome network & Crawling, following a chemical & Trained on examples from a hand-built controller \\
BAAIWorm~\citep{zhao2024} & 136, detailed cells & Moving toward food in a zigzag & Weights fitted to recorded activity patterns, plus a readout layer to the muscles \\
modWorm~\citep{kim2025} & 279 & Forward and backward crawling, turns, avoidance, touch responses & Strengths from the map with one factor per type of contact; started by injected current or outside force \\
Chung and Kim~\citep{chung2026} & Connectome network & Forward and backward crawling & Weights optimized \\
Li~\citep{li2026} & 283 & Crawling, salt and escape behaviors & No trained parameter, by its own account \\
Lee~\citep{lee2026} & 302, fixed & Reaching an odor source & Fitted once to a signal atlas; a trained outside controller stimulates five interneuron types \\
r-elegans~\citep{relegans} & 302 & Approaching one chemical, backing away from another & One unchanged worm, reported in a public log \\
This work & 302 & 14 of 20 abilities steadily, 16 by averages over seeds & Selection, then 42 hand-set lines; no outside controller \\
\bottomrule
\end{tabular}
\end{table}

Lee's model is the closest to ours, and the two ask different questions~\citep{lee2026}. By its summary, Lee kept a 302-neuron network fixed and put the adaptation outside it: a trained controller chooses when to stimulate five types of interneuron, and the task is reaching an odor source. Stimulating only sensory neurons did no better than chance. Our additions are fixed lines between the neurons, set by hand once, with no controller outside, and the same settings are scored on 20 abilities. In both models the wiring needed help. Our shuffles ask how a finished model, with all its settings kept, takes a change of wiring. Tuning again on each shuffled map would ask a different question. We have read only the summary of that preprint, so the comparison is still to be checked against the full text.

\textbf{Connectomes and signs.} The wiring map lists contacts, not signs, strengths or time courses. Fenyves et al. predict the sign of more than two thirds of the chemical synapses from gene expression~\citep{fenyves2020}. Bentley et al. add monoamine and neuropeptide layers and find that nearly all monoamine links run outside the synapses~\citep{bentley2016}. Beiran and Litwin-Kumar show in theory that a connectome alone often leaves the activity of a network open, and that recordings from a few neurons can settle it~\citep{beiran2025}. Our results fit that warning.

\textbf{Circuit and body models.} Rakowski et al. used cell-removal data to infer that the neurons choosing between forward and backward movement are mostly or all inhibitory~\citep{rakowski2013}. Later recordings give a richer picture, in which AVA holds AVB back on a fast timescale and excites it on a slow one~\citep{meng2024}. Boyle et al. showed that one circuit with body feedback can both swim and crawl~\citep{boyle2012}. Olivares et al. evolved ventral cord circuits that make their own rhythm, without a body~\citep{olivares2018} and with one~\citep{olivares2021}, while Zhao et al. let feedback between motor neurons and muscles drive it~\citep{zhao2025}. The neuron DVA responds to compression rather than stretch~\citep{das2021}, and SMDD senses the bend of the head~\citep{yeon2018}. Hironaka and Sumi built a small network whose salt preference depends on memory~\citep{hironaka2025}.

\textbf{Testing brain models.} Shiu et al. built a model of the adult fly brain from its connectome and predicted transmitters, and 91\% of 164 predictions they could test agreed with experiment~\citep{shiu2024}. Our model has no such record of predictions. Jonas and Kording ran common neuroscience analyses on a microprocessor, found that they missed how it works, and argued for testing methods on systems that are fully known~\citep{jonas2017}. A simulation is such a system.

\section{Methods}\label{sec:methods}

\begin{figure}[t!]
\centering\includegraphics[width=.86\linewidth]{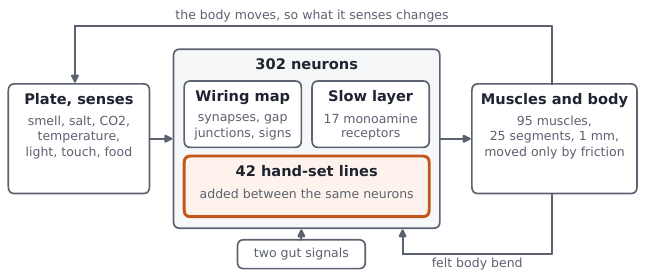}
\caption{The model. Nothing outside the network moves the body. The lines in orange were set by hand. The two gut signals stand in for a gut that is not modeled.}\label{fig:model}
\end{figure}

\subsection{Network}\label{sec:network}

The network has 302 neurons. Chemical synapses and gap junctions come from the adult hermaphrodite map of Cook et al.~\citep{cook2019}. Signs come from Fenyves et al.~\citep{fenyves2020} and the CeNGEN expression atlas~\citep{taylor2021}, and we set six groups of signs by hand. A slow layer of 17 monoamine receptors follows Bentley et al.~\citep{bentley2016} and shifts cell thresholds. Neuropeptides, which form a dense network of their own~\citep{ripollsanchez2023,beets2023}, are not modeled.

Each cell has one graded, unitless voltage $V$, with no spikes and no ion channels. The voltage relaxes toward

\begin{equation}
V_i^{\infty}=\frac{V_{\mathrm{rest}}+I_i-a_i+S_i+G_i}{1+\sum_j w_{ij}\,o_j+\sum_j g_{ij}}
\end{equation}

where the synapses give $S_i=\sum_j w_{ij}\,e_{ij}\,o_j$, the gap junctions give $G_i=\sum_j g_{ij}\,V_j$, and $o_j$ is the output of cell $j$, an S-shaped function of its voltage. Here $w$ is synapse strength and $g$ is gap-junction strength. The factor $e$ is 1 for exciting synapses and $-$0.5 for inhibiting ones, $a$ is a slow fatigue, and $I$ is input from the senses, noise, body bend and the hand-set lines of section~\ref{sec:additions}. The time step is 25 ms. Appendix~\ref{app:model} gives the full equations.

\subsection{Choosing the parameters}\label{sec:params}

The strengths, thresholds and time constants came from 160 generations of selection without gradients, scored on movement alone and not on touch or smell. The starting population came from earlier runs selected on published cell-removal data~\citep{rakowski2013}, so the network is not independent of those data, although they did not count in these 160 generations. Appendix~\ref{app:selection} gives the procedure.

All runs use one saved file, and from it a fixed set of eight parameter sets, the eight that scored best. This is an ensemble and not one single network. The worms take the eight sets in turn, so every test holds all eight in equal or nearly equal shares. The eight are close relatives: on average 77\% of their cell-class strengths are identical to those of the first set. Our scores are averages over all worms in a test. Each worm also gets its own small random changes, about 10\% to every connection, threshold and time constant, drawn from the seed and fixed for that worm (appendix~\ref{app:model}). Learning rules are switched off, and this is not a model of a newly hatched worm.

\subsection{Hand-set additions}\label{sec:additions}

The selected network shows almost none of the abilities, so we added connections by hand. There are 42 lines in table~\ref{tab:fortytwo}. Four repeat others and three differ only in strength, so they act as 36 different connections. Together they cover 385 pairs of different cells: 108 have a chemical synapse in the wiring map, 6 have only a gap junction, and 271 have no direct contact. There are five kinds of line:
\begin{itemize}
  \item 24 plain lines, which act when a source cell rises above its own 30-second average by a set amount;
  \item 7 level lines, which compare the source with a fixed floor;
  \item 1 two-way line, which passes on both rises and falls from the average;
  \item 8 slow lines, which hold a trace for some seconds;
  \item 2 memory lines, which hold a two-way trace for 60 seconds.
\end{itemize}

No single synapse can do all this. The lines act on 45 of the 302 neurons. Their strengths run from 0.6 to 1,000, while the synapses onto one cell share a total near 1 (appendix~\ref{app:model}).

We measured how much of the drive they supply to the five command cell types that choose between forward and backward movement (AVA, AVB, AVD, AVE and PVC). The lines make up 94 to 95\% of the total for AVA and AVE, 84 to 86\% for AVD, and 79 to 89\% for AVB and PVC. Five of the lines (16, 17, 20, 21 and 31) run among the command cells themselves.

Some cell properties are set by hand too: six signs, the time constants of PLM and PVM, and how strongly motor cells feel the bend. That last strength is a quarter of the selected value in the forward motor cells (appendix~\ref{app:selection}). The backward motor cells near the tail also feel their own bend, which produces the backward wave. ``The network as selected'' has neither the lines nor these settings.

Two signals stay outside the network because the gut is not modeled. A gut-full signal drives the cell RIS when the worm is less than 30\% hungry and its nose is on food. A 47-second clock drives AVL and DVB, close to the roughly 45-second cycle of real worms~\citep{jiang2022}, and pauses during a back-up or when the worm is starving. With both taken out on one seed, only defecation stopped. Nothing else moves the worm: early versions produced some abilities with rules written in code, and we checked that none remain (appendix~\ref{app:audit}).

\subsection{Body, senses and plate}\label{sec:body}

The body is a two-dimensional chain of 25 stiff segments, 1 mm long, bent by 95 muscles and moved only by friction. Drag on agar is 3.2 \textmu{}N$\cdot$s/mm\textsuperscript{2} lengthwise and 128 \textmu{}N$\cdot$s/mm\textsuperscript{2} sideways~\citep{boyle2012}, and bending stiffness is 0.095 \textmu{}N$\cdot$mm\textsuperscript{2}~\citep{fangyen2010}. Forward (B) motor cells feel the bend (proprioception) about 200 \textmu{}m ahead of their own muscles, the reach measured in real worms~\citep{wen2012}. The plate is a 50 mm square on which smell, salt, CO2 and the scent of other worms spread by diffusion. Sense cells receive smell, salt, temperature, light, touch, CO2 and food signals at their positions on the body.

\subsection{Tests and pass marks}\label{sec:tests}

Each of the 20 abilities has a pass mark (table~\ref{tab:abilities}). An ability passes on a seed only if every part of its mark is met. The marks are ours, and the names say what we measured, not more (table~\ref{tab:abilities}). Straight course, back-up and turn were compared with our analysis of real-worm recordings from Roberts et al.~\citep{roberts2016}, and search with those of L\'opez-Cruz et al.~\citep{lopezcruz2019}. The body-sense mark is built around a measured slope~\citep{wen2012}. The rest are our own choices.

Two marks were lowered on December 28, 2026, after an earlier version had narrowly missed them: nose touch from 0.60 to 0.50 of trials, and backing speed from 0.10 to 0.08 mm/s. No mark has changed since. Under the first marks the average nose touch would fail (\noseShare{} against 0.60) and the count would be 15, not 16. The backing speed (\backSpeed{} mm/s) would still pass.

A response that starts a back-up must also happen 0.4 more often than back-ups happen by chance, and 0.4 more often than in the network as selected. For tail touch, where the worm should speed up, the margin over chance is 0.2. We measure chance in worms that are never stimulated, at random moments matched on how fast the worm was moving. At first we used a sham moment 10 s after each stimulus. AI reviews of a draft asked whether the worm had recovered by then, and it had not: it backed up at 1 to 4\% of those moments, against 11 to 14\% in untouched worms. We changed the control on December 30, not the marks. The tests with lines or neurons taken out, with one set alone and with all contacts the same size still use the old sham. Search after food needs 1.5 times the back-ups of worms that never met food, and a turn needs 1.5 times the heading change of an equal stretch without one (section~\ref{sec:fails}). Speed is two averages that include slow and backward movement (note to table~\ref{tab:abilities}). Forward crawling is faster (section~\ref{sec:limits}). The bare plate uses 24 worms for 5 minutes. Touch, chemical and light tests use 8 worms with 9 stimuli each, so 72 trials. The other plates use 192 worms.

\subsection{Tuning seeds and fresh seeds}\label{sec:seeds}

The lines were tuned by hand and by parameter sweeps against these same tests. Random seeds 7001 and 7002 judged every setting, and seeds 7011 to 7016 were also used for the turn. We tried several hundred settings, about 200 of them on December 28 and 29. Results on these seeds are therefore not independent of the tuning.

For the final test we wrote down a plan before running it. A fresh seed changes the noise, the plates and the small random differences between worms, not the tasks or the marks. So this tests robustness, not new behavior:
\begin{itemize}
  \item every ability on 20 fresh seeds (7101 to 7120), with 95\% Wilson intervals;
  \item real neurons removed, on 5 seeds each;
  \item our lines taken out, all together and in six groups, on 3 seeds each;
  \item five shuffled wirings that keep every cell's number of partners, and one wiring in which all contacts have the same size, on 2 seeds.
\end{itemize}
We call an ability steady here if it passed on at least 17 of the 20 seeds.

After AI reviews of a first draft we added a fifth part: every mapped synapse and gap junction between neurons set to zero, on seeds 7101 to 7105. The 42 lines, the monoamine layer, the two gut signals, the senses and the body stay. Two things from the map stay too: which muscles a motor cell pulls, and which command cells switch on its feeling of the bend. We call this ``connections zeroed''. We wrote down before the run how to read it. The lines and the body carry an ability if it passes on at least 4 of the 5 seeds. An ability needs the connections if it passes on at most one while the full worm passes on at least four. Anything else is mixed.

\section{Results}\label{sec:results}

The lines dominate. They supply 79 to 95\% of the drive to the command cells that choose between forward and backward movement (section~\ref{sec:additions}).

\subsection{The wiring without our lines}\label{sec:adds}

We took out all 42 lines and left everything else as it was, including the few cell properties set by hand. On each of three seeds the network met 1 of the 14 marks tested, more back-ups after food, against 12, 13 and 13 with the lines (figure~\ref{fig:controls}, top row). It moves at about 0.07 mm/s but gets nowhere: over the whole run that comes to 0.003 to 0.006 mm/s, against 0.18 to 0.20 with the lines. Most losses are one failure, a lost crawl.

Every group of lines had a cost when removed, except the two lines made for the turn (table~\ref{tab:lines}). The lines that push the crawl forward and the lines that steer matter most: without either group the worm keeps 4 or 5 marks.

\subsection{Twenty fresh seeds with the lines}\label{sec:score}

\begin{figure}[t!]
\centering\includegraphics[width=.94\linewidth]{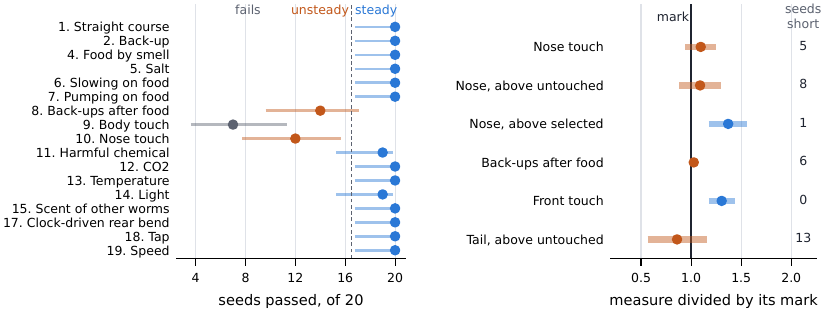}
\caption{Version \ver{} on 20 fresh seeds. Left: seeds on which each ability passed, with the 95\% interval. Right: the measures behind the two unsteady abilities and body touch, each divided by its own mark, so that 1 is the mark. Dots are means and bars one standard deviation. Body touch, in gray on the left, fails. Table~\ref{tab:spread} has the numbers. Three of the 20 abilities are left out: the turn (3) and rest when full (16) are not counted, and body sense (20) has its own test (section~\ref{sec:fails}).}\label{fig:seeds}
\end{figure}

With the lines, 14 abilities are steady: twelve passed on every one of 20 fresh seeds and two more on 19 (table~\ref{tab:abilities}, figure~\ref{fig:seeds}). Two are unsteady, search after food with 14 seeds and nose touch with 12, but their measures averaged over the seeds still meet the marks. So the averages meet 16 marks, which is our count. A single seed meets 14 to 16, 15.2 on average: six seeds meet all 16, twelve meet 15 and two meet 14. The count includes speed, though the worm crawls about twice as fast as a real one: it meets that mark, at 0.19 mm/s, only because the mark averages in slow moments and backward movement (section~\ref{sec:limits}). Body touch fails: the front half passes every seed, the tail half 7.

\begin{table}[t!]
\caption{The 20 abilities of version \ver{} on 20 fresh seeds, named by what was measured.}\label{tab:abilities}
\centering\footnotesize\setlength{\tabcolsep}{3pt}
\begin{tabular}{@{}>{\raggedright\arraybackslash}p{1.2in}>{\raggedright\arraybackslash}p{1.95in}>{\raggedright\arraybackslash}p{0.48in}>{\raggedright\arraybackslash}p{0.55in}>{\raggedright\arraybackslash}p{0.5in}>{\raggedright\arraybackslash}p{0.42in}@{}}
\toprule
Ability & Pass mark & Seeds passed & 95\% interval (\%) & Shuffles passed & Zeroed \\
\midrule
1. Straight course & Net distance over path 0.09 to 0.34, and above the network as selected & 20 & 84 to 100 & 0 of 10 & 5 of 5 \\
2. Back-up (reversal) & At least 0.5 a minute, with a tail-to-head wave in at least 60\% of samples & 20 & 84 to 100 & 0 of 10 & 0 of 5 \\
3. Turn after back-up & Heading change at least 1.5 times that of stretches without a back-up & 0 of 5 &  & Not run & Not run \\
4. Food by smell (chemotaxis) & Share reaching food at least 0.15 above both controls & 20 & 84 to 100 & 0 of 10 & 0 of 5 \\
5. Salt (chemotaxis) & Level at the nose rises by over 2 SE more than without cue wiring & 20 & 84 to 100 & 0 of 10 & 5 of 5 \\
6. Slowing on food & Speed on food at most 0.7 of speed off food, still moving & 20 & 84 to 100 & 0 of 10 & 3 of 5 \\
7. Pumping on food (eating) & Pumping on food at least 1.5 times off food & 20 & 84 to 100 & 10 of 10 & 5 of 5 \\
8. More back-ups after leaving food (local search) & At least 1.5 times those of worms that never met food & 14 & 48 to 85 & 3 of 10 & 5 of 5 \\
9. Body touch & Front: backs up in at least 0.6 of trials. Tail: speeds up in 0.2 more trials than untouched worms, backs up in at most 0.1 & 7 & 18 to 57 & 0 of 10 & 0 of 5 \\
10. Nose touch & Backs up in at least 0.5 of trials & 12 & 39 to 78 & 0 of 10 & 3 of 5 \\
11. Harmful chemical & Backs up in at least 0.6 of trials & 19 & 76 to 99 & 0 of 10 & 5 of 5 \\
12. CO2 & Level at the nose falls by over 2 SE more than without cue wiring & 20 & 84 to 100 & 2 of 10 & 5 of 5 \\
13. Temperature & As CO2 & 20 & 84 to 100 & 2 of 10 & 5 of 5 \\
14. Light & Backs up in at least 0.6 of trials & 19 & 76 to 99 & 2 of 10 & 5 of 5 \\
15. Scent of other worms & As CO2 & 20 & 84 to 100 & 0 of 10 & 0 of 5 \\
16. Rest when full & Not counted: the test read the model's own gut signal, not the body & Not shown &  & Not run & Not run \\
17. Clock-driven rear bend (for defecation) & Rear bend at the clock signal at least 1.2 times that 5 s later & 20 & 84 to 100 & 9 of 10 & 5 of 5 \\
18. Tap & Backs up in at least 0.6 of trials & 20 & 84 to 100 & 0 of 10 & 4 of 5 \\
19. Speed & Two averages (see note), each 0.1 to 0.3 mm/s. Backing 0.08 to 0.3 mm/s & 20 & 84 to 100 & 0 of 10 & 0 of 5 \\
20. Body sense (proprioception) & Middle held straight: bending behind it at most 0.6 of free. Middle held bent: slope 0.31 to 0.93 & 0 of 2 &  & Not run & Not run \\
\bottomrule
\end{tabular}
\par\vskip 4pt\parbox{\linewidth}{\footnotesize SE is the standard error of the difference, and the interval is for the share of seeds that pass. Every response scored by backing up must also happen 0.4 more often than in untouched worms and than in the network as selected, and the tail response must beat that network too. With our earlier control nose touch passed on 15 seeds and body touch on 13 (section~\ref{sec:tests}), and with our earlier comparison the turn passed on 17 (section~\ref{sec:fails}). Speed is two averages along the body, both held to 0.1 to 0.3 mm/s. The first, 0.193, covers the plate with food, all time off food while the network's back-up state is off, and still holds slow moments and backward sliding. The second, 0.189, covers the whole 5-minute run on the bare plate, with backward movement counted as negative. ``Shuffles passed'' counts five shuffled wirings with two seeds each. All columns use untouched worms as the control. Nose touch failed with the real wiring on one of those two seeds. ``Zeroed'' counts five seeds with every mapped connection between neurons at zero and the lines kept (section~\ref{sec:zero}).
\unskip}
\end{table}

\textbf{One setting alone.} We ran one of the eight parameter sets by itself, with no differences between worms, on seeds 7116 to 7120. It was the best by the selection's own score. By a rule written first, its average had to come within one ability of the mix, and nothing that the mix passes on all five seeds could fall to two or fewer. It fails: it met 12.0 of the 16 marks a seed, against 15.2 for the mix. Twelve abilities passed on every seed, but nose touch, harmful chemical and light passed on none, against all five for the mix. But this set turned out to be the weakest. Run alone on seeds 7101 and 7102 with the differences between worms kept, the eight sets met 12.5 to 16.0 marks on average, this one 12.5. The mix met 14.5, and four of the sets met more. All of these runs use the old sham. Whether a better single set holds on fresh seeds is left for later work.

\lookedat

\subsection{The lines with the connections zeroed}\label{sec:zero}

\begin{figure}[t!]
\centering\includegraphics[width=.91\linewidth]{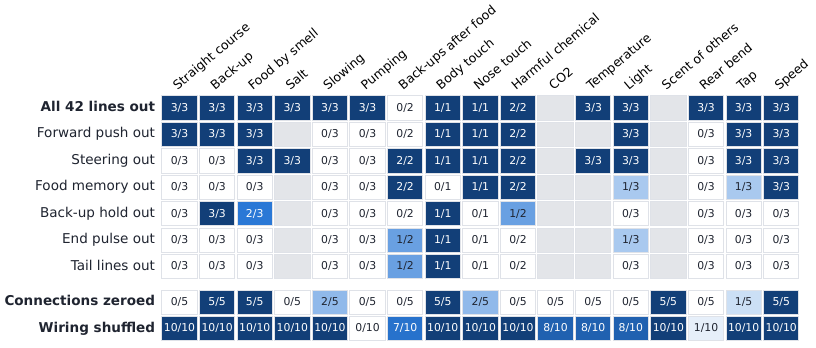}
\caption{What each change costs. Top: seeds on which an ability was lost when lines were taken out, of the seeds (at most 3) on which the full worm had it. Bottom: runs in which an ability failed with the connections zeroed (of 5) and with shuffled wiring (of 10). For body touch, nose touch, harmful chemical, light and tap, the bottom two rows are read against untouched worms and the top rows against the old sham. A test that could not be read counts as failed. Gray cells were not run or had nothing to lose. The turn is left out.}\label{fig:controls}
\end{figure}

We also ran the opposite test and set every mapped connection between neurons to zero, keeping the lines and the body (section~\ref{sec:seeds}). We tested the 16 abilities that we count and body touch, which fails here too. Of the 16 this worm meets 12, 11, 10, 10 and 12 on five seeds, against 15 or 16 for the full worm (table~\ref{tab:abilities}, figure~\ref{fig:controls}). Its responses are read against untouched worms of its own kind.

Ten abilities pass on at least four of the five seeds, so the lines and the body carry them alone: salt, CO2, temperature, light, harmful chemical, tap, pumping, the rear bend, more back-ups after food, and the straight course. So most answers to a single stimulus are ours and not the wiring's. Nose touch is mixed, with 3 of 5 seeds against 2 for the full worm. This worm only drifts tail first, at 0.03 mm/s. Four of the ten need no net forward movement: straight course, salt, CO2 and temperature. Nor does slowing, which is mixed (3 seeds). Salt, CO2 and temperature ask only that the level at the nose differs by over 2 SE from worms without the cue. The lines from ASE, BAG and AFD run straight to AVE, which here can still act on the body through other lines and the feeling of the bend.

Four abilities need the connections: speed, back-up with a proper backward wave, food by smell and the scent of other worms. The crawl, then, and what rests on it, takes both.

\textbf{Shuffled wiring.} With the lines kept and the wiring shuffled under them, five shuffles on two seeds, ten of the 16 abilities failed in all ten runs. The shuffled worms barely move, at 0.02 mm/s or less. A wrong wiring does more harm than zeroed connections. Salt, CO2 and temperature pass on 0, 2 and 2 of the ten shuffled runs, and on all five with the connections zeroed. Nose touch, harmful chemical, light and tap together pass 2 of 40 tests with shuffled wiring (5\%, seeds 7101 and 7102), 17 of 20 with the connections zeroed (85\%) and 16 of 20 in the full worm (80\%), both on seeds 7101 to 7105. All are read against untouched worms. In four of the five shuffles the worm hardly backs up at all, stimulated or not. So these answers do not need the right wiring, but a wrong one disturbs them. Pumping passed in all ten runs and the rear bend in nine: their lines run straight to the working cells. In a wiring where all contacts have the same size, the worm still crawled, pumped, slowed on food and used CO2 and scent, but it lost back-up, food by smell, harmful chemical, tap and speed. Scent is our clearest case for the wiring: it fails with the connections zeroed and on every shuffle, but not when only the sizes of the contacts are lost. The settings were tuned on the real wiring, so this shows what this worm needs, not what any worm would.

\subsection{Signals in the model and in real brains}\label{sec:atlas}

We compared the model with recordings in which light switched on single neurons while the rest of the brain was watched~\citep{randi2023}. We pulsed each of 141 neurons in the model, ranked the responses of all other neurons against the real ones, and averaged the rank correlations (appendix~\ref{app:audit}).

The model showed no agreement: 0.015 (95\% interval $-$0.011 to 0.041) and $-$0.013 ($-$0.040 to 0.012) on the two tuning seeds. For comparison, simply ranking the other neurons by how near their cell bodies lie scored 0.23, and one half of the real data against the other half 0.15. The halves are noisier, so this is no ceiling.

We then scored each step from the map to the model, on one seed (table~\ref{tab:steps}). The contact counts agree weakly with the recordings, 0.10 and with our signs 0.08. When the same map runs as a network of our neurons, before any cell value is selected and before any line is added, the score drops to 0.02. The later steps cannot be told apart. So the first drop we see comes where the map becomes a running network, before any selection or line. The cause is open.

\subsection{Removing real neurons}\label{sec:removals}

We removed 13 cells or groups of cells and compared the result with what is expected from the worm's biology (appendix~\ref{app:audit}). Ten agreed (table~\ref{tab:removals}). Three did not, because an ability fell that we had not listed or an expected fall was unclear. Agreement shows that the ability runs through that cell, not that the wiring predicts it: one of our lines usually starts there.

\subsection{What fails or is unsteady}\label{sec:fails}

\textbf{Turn after a back-up.} The first version of this paper counted this ability, because 17 of 20 seeds passed its test. But that test compared back-ups only with rare stretches far from any back-up. We now compare them with any stretch of equal length without one (appendix~\ref{app:audit}). The heading changed by 75 to 87 degrees across a back-up and by 65 to 90 without one. The ratio, 0.84 to 1.28, missed the mark of 1.5 on all five seeds: the worm turns about as much at other times.

\textbf{Resting when full.} We do not count it. Its test read the model's own gut-full signal and not the body. A full worm moved on food about as fast as a hungry one, 0.112 against 0.119 mm/s, and stood still as often. In real worms the peptide FLP-11 carries the signal on~\citep{makino2021}, and we model no peptides.

\textbf{Body sense.} This fails on both seeds tested. With the middle of the body held straight, the part behind still bends 0.81 and 0.84 as much as in a free worm, against a mark of at most 0.60. With the middle held bent, it follows too strongly, with a slope of 1.47 and 1.46 against 0.62 in real worms~\citep{wen2012}.

\textbf{Search after food.} Real worms reverse and turn more often just after they are taken off food~\citep{lopezcruz2019,gray2005}. The model backs up \searchFed{} times a minute then, against \searchNever{} for worms that never met food. That is just above our mark of 1.5 times, so 6 of 20 seeds miss it. It comes from two memory lines that start at ADE.

\textbf{Touch.} On average nose touch just meets its mark and the tail response just misses (table~\ref{tab:spread}).

\section{Limitations}\label{sec:limits}

\begin{itemize}
  \item \textbf{One way of using the map.} Our strengths came from one selection run, scored on movement and not on brain recordings. Other strengths or richer cells might do more.
  \item \textbf{Hand-set lines are not biology.} 271 of the 385 pairs they join have no direct contact in the wiring map, and no synapse does what some of them do.
  \item \textbf{Not a prediction.} The lines were tuned against these same 20 tests and never met a new one.
  \item \textbf{A mix, and our own marks.} The scores come from eight sets. We lowered two of our marks.
  \item \textbf{Weak marks.} Drifting is enough to pass straight course, slowing, salt, CO2 and temperature.
  \item \textbf{The crawl is too fast.} On the bare plate, with all backward movement left out, the worm goes 0.37 mm/s (0.35 to 0.39 over the 20 seeds), and 0.56 in forward stretches of 10 s or more. The mark does not test these figures. Its two averages (note to table~\ref{tab:abilities}) stay under 0.3 because they include backward movement. Whenever it moves, either way, our worm goes 0.31 mm/s, about twice the 0.16 in our analysis of real worms~\citep{roberts2016}. In the long stretches 1.7 waves a second run down the body. Real worms crawl at about 0.5 and swim at about 2~\citep{boyle2012}. In a first test, 12 times slower motor and command cells gave 0.6 waves a second at 0.17 mm/s, with nothing else tested. Body sense fails too (section~\ref{sec:fails}). We have not tested whether the two are linked.
  \item \textbf{Unrealistic voltages.} Converted roughly, they go beyond the range of real cells.
  \item \textbf{Too many back-ups off food.} Worms that never met food back up \searchNever{} times a minute, against 0.25 to 0.4 in real worms long off food~\citep{lopezcruz2019,gray2005}.
\end{itemize}

\section{Conclusion}\label{sec:conclusion}

By itself, in this model, the real wiring did very little. Forty-two connections added by hand brought it to 14 steady abilities and, averaged over the seeds, to 16 marks. Most of its answers to a single stimulus are the work of those lines and survive with every mapped connection between neurons set to zero. Crawling took the wiring and the lines together. Even then it crawls too fast and does not carry signals as a real worm's brain does. A simulated worm can pass many tests while its brain is wrong, so a score should come with what was added by hand and a check against brain recordings.

\section{Data, code and AI tools}\label{sec:data}

The code, settings, saved brain and scores are at \href{https://github.com/fbobe321/voyager/tree/main/worm302}{github.com/fbobe321/voyager}, folder worm302. Commit \codeCommit{} holds version \ver{}. Its readme and table script still count the turn. The current readme does not. The wiring, sign, muscle and monoamine files are not included, because they are built from other groups' published data~\citep{cook2019,fenyves2020,taylor2021,bentley2016}.

AI tools, mainly Claude~\citep{claude}, wrote much of the code and helped run the experiments and draft the text, and ChatGPT~\citep{chatgpt} and Gemini~\citep{gemini} helped with literature and reviews; the author directed the work and takes full responsibility for it.

\bibliographystyle{unsrtnat}
{\small\setlength{\bibsep}{2.5pt plus 1pt}\bibliography{references}}
\clearpage
\appendix
\section{The model in full}\label{app:model}

The equations and values below were read out of the simulation code and the saved parameter file. A range means that the value differs between the eight parameter sets.

\textbf{Cells.} The voltage of cell $i$ moves toward $V_i^{\infty}$ of section~\ref{sec:network} in each 25 ms step $\Delta t$:
\begin{equation}
V_i \leftarrow V_i^{\infty}+(V_i-V_i^{\infty})\,e^{-\Delta t\,D_i/\tau_i},\qquad D_i=1+\sum_j w_{ij}\,o_j+\sum_j g_{ij}
\end{equation}

The output, and the fatigue that follows it, are
\begin{equation}
o_i=\frac{1}{1+e^{-\beta_i (V_i-\theta_i)}},\qquad \tau_a\,\frac{da_i}{dt}=b\,o_i-a_i
\end{equation}

The resting voltage is 0.2. The steepness $\beta$ is 5, and 10.8 for the five command cell types. The threshold $\theta$ is 0.3 times a factor for the cell's class, less the shift from the monoamine layer. The fatigue has $b=2.83$ and $\tau_a$ of 3.0 to 3.4 s. The time constant $\tau$ is 0.014 to 0.017 s for motor and command cells. For the others it is 2.1 to 2.4 s times a class factor, and at least 0.1 s.

\textbf{Synapses and gap junctions.} With $n_{ij}$ the number of contacts from cell $j$ to cell $i$ in the wiring map and $f_j$ a factor for the sender's class,
\begin{equation}
w_{ij}=s\,f_j\,\frac{n_{ij}^{\,p}}{\sum_k n_{ik}^{\,p}},\qquad g_{ij}=0.049\,\sqrt{h_i h_j}\,\frac{m_{ij}}{\sqrt{\sum_k m_{ik}\,\sum_k m_{jk}}}
\end{equation}

Here $p$ is 0.44 to 0.46, and $s$ is 0.545 for exciting and 1.054 for inhibiting synapses. $m_{ij}$ is the size of the gap junction and $h$ a second class factor. The contact counts onto a cell are thus turned into shares that add up to 1, before the scaling by sign ($s$) and by the sender's class ($f_j$). The number of contacts a cell has does not by itself make its input larger. There are 3,671 synaptic pairs, 15.7\% of them inhibiting, and 1,093 gap-junction pairs.

\textbf{Individuals.} Every synapse, gap junction, time constant and threshold of every worm is multiplied by its own random factor with a spread of 10\%, drawn from the seed and fixed for that worm.

\textbf{Monoamines.} Each of 17 receptor types has a pool that follows the mean output of the cells that release its transmitter, with a time constant of 0.5 to 255 s. The pool times the receptor's strength, $-$0.76 to 0.69, lowers the threshold of the cells that carry the receptor. The receptors \emph{mod-1}, \emph{lgc-53} and \emph{lgc-55} can only calm.

\textbf{Input to the cells.} The input $I_i$ is the sum of these parts:
\begin{itemize}
  \item senses: 9.56 times the sense signal times a class factor. Smell, salt, temperature and CO2 are read as changes against the last 5 or 10 s, each signal is limited in size, and each carries noise of 0.05. A touch reaches the touch neurons for 0.5 s and does not push the body;
  \item noise in every cell, size 0.02 with a memory of 0.15 s, and extra noise in the command cells, size 0.095 with a memory of 16 s;
  \item body bend: 18 forward (B) motor cells feel the five joints ahead of their own muscles at a strength of 3.5 to 3.75, 21 backward (A) cells the five joints behind at 1.58, and 13 head cells (SMD, RMD and SMB) the first seven joints at $-$1.1 to $-$2.0, all in units of 10 per mm. The command cells that contact a motor cell switch this feeling on. Six backward cells of the tail (DA8, DA9 and VA9 to VA12) also feel the last seven joints at $-$12, set by hand;
  \item body bend in DVA: 0.22 to 0.28 times the mean size of the bend;
  \item the command cells' own output, averaged over 3 to 4 s and fed back at 0.84 in the forward and 0.14 to 0.15 in the backward cells, and a plateau at high output that is almost never reached;
  \item the 42 lines of appendix~\ref{app:lines};
  \item the two gut signals: 2 into RIS on food when hunger is below 0.3, and 1.5 into AVL and DVB for 1 s in every 47 s.
\end{itemize}

\textbf{Muscles and body.} The pull of each muscle is 4.05 times the weighted sum of its motor cells' outputs, limited to between 0 and 1, with the inhibiting cells counted as negative. Muscles follow within 0.1 s. A full pull on one side asks for a bend of 20 per mm. The body is moved only by the balance of this pull, its stiffness and the drag on its 25 segments.

\textbf{Plate.} The plate is a 128 by 128 grid with three patches of food, 2 to 5 mm in radius. How fast smells spread and how fast food is eaten are our own guesses.

\section{How the parameters were chosen}\label{app:selection}

A population of 32 parameter sets went through 160 generations. In each generation every set was run and scored. The best quarter, 8 sets, lived on and was scored again. The other 24 were replaced by changed copies of the best 8, and about two in five of these copies mixed two parents. Most copies had 8\% of their values changed by a random factor, and one in five had 20\% changed by a larger one. Each set was scored on 8 worms on a bare plate. The score was 1.5 times the fit to the rates and lengths of forward and backward stretches in real worms~\citep{rakowski2013}, plus a term for backing up, 1.5 times a term for crawling and a term for turning. The turning term reached its ceiling early and had failed a control, so it added little. A set's rank used its average score over all the generations it had lived through, less a penalty for sets scored only a few times. No gradients were used.

\textbf{Selected:} five factors for each of 119 cell classes (output strength, gap-junction strength, time constant, threshold and sensitivity of sense cells), a strength and a time constant for each of 17 monoamine receptors, and the constants shared by all cells that are listed in appendix~\ref{app:model}. Left and right partners and numbered motor cells of one kind form one class.

\textbf{Fixed:} the wiring, the signs, the map from nerve to muscle, which receptor sits on which cell, the resting voltage, the basic steepness, the factor of $-$0.5 for inhibition, the body, the plate and the senses.

\textbf{Set by hand afterwards:} the 42 lines, the two gut signals, the time constants of PLM and PVM, the feeling of the bend in the forward motor cells (a quarter of the selected value, because at full strength an earlier version coiled and lay still 28\% of the time) and in the backward cells of the tail.

The learning parameters are also in the file, but learning is switched off and they do nothing here.

\section{The 42 lines}\label{app:lines}

Each line adds to its target cells the strength times the mean output of its source cells, read in one of five ways. \emph{Rise}: the output above the source's own 30-second average, counted only beyond the given number of its usual spreads (one spread is one standard deviation). \emph{Two-way}: rises and falls against that average. \emph{Level}: the output minus the floor, so that below the floor the effect reverses. \emph{Slow}: the average over the given time minus the floor, never below zero. \emph{Memory}: the same average, but below the floor the effect reverses. A negative strength calms the target. A name without L or R means both sides. Lines 13, 14, 28 and 29 repeat 6, 7, 3 and 4, so their strengths add.

{\footnotesize\setlength{\tabcolsep}{3pt}
\begin{longtable}{@{}>{\raggedright\arraybackslash}p{0.2in}>{\raggedright\arraybackslash}p{0.95in}>{\raggedright\arraybackslash}p{0.95in}>{\raggedright\arraybackslash}p{0.65in}>{\raggedright\arraybackslash}p{0.5in}>{\raggedright\arraybackslash}p{0.65in}>{\raggedright\arraybackslash}p{1.15in}@{}}
\caption{The 42 hand-set lines of version \ver{}.}\label{tab:fortytwo}\\
\toprule
No. & From & To & Kind & Strength & Floor or threshold & Made for \\
\midrule\endfirsthead
\toprule
No. & From & To & Kind & Strength & Floor or threshold & Made for \\
\midrule\endhead
\bottomrule\endfoot
1 & CEP (4), ADE & MC, M3, M4 & level & 30 & 0.7 & eating \\
2 & RIS & AVB, PVC & level & $-$5 & 0.2 & rest when full (doesn't work in this version) \\
3 & AVL, DVB & VB10-11, VA11-12 & rise & 30 & 0 spreads & defecation \\
4 & AVL, DVB & DB6-7, DA8-9 & rise & $-$30 & 0 spreads & defecation \\
5 & AFD & AVE & rise & 15 & 0 spreads & temperature \\
6 & ASEL & AVE & rise & $-$100 & 0 spreads & salt \\
7 & ASER & AVE & rise & 100 & 0 spreads & salt \\
8 & AFD & AVE & rise & 35 & 0 spreads & temperature \\
9 & CEP (4), ADE & AVB, PVC & level & 0.6 & 0.35 & straight course \\
10 & AWC & AVE & two-way & 1000 & none & food by smell \\
11 & BAG & AVE & rise & 200 & 0.75 spreads & CO2 \\
12 & AFD & AVE & rise & 50 & 0 spreads & temperature \\
13 & ASEL & AVE & rise & $-$100 & 0 spreads & salt (repeat of 6) \\
14 & ASER & AVE & rise & 100 & 0 spreads & salt (repeat of 7) \\
15 & ALM, AVM & AVE & rise & 60 & 1 spread & front touch \\
16 & AVA, AVE, AVD & AVA, AVE, AVD & level & 14 & 0.6 & back-up: hold \\
17 & AVA, AVE, AVD & AVB, PVC & level & $-$14 & 0.3 & back-up: stops forward cells \\
18 & ALM, AVM, ASH, FLP & AVA, AVD & rise & 350 & 1 spread & front, harsh and nose touch, harmful chemical, light \\
19 & ASH & AVA, AVD & rise & 60 & 1 spread & harmful chemical, light \\
20 & AVA, AVE, AVD & AVA, AVE, AVD & slow 0.5 s & 12 & 0.5 & back-up: start \\
21 & AVA, AVE, AVD & AVA, AVE, AVD & slow 6 s & $-$12 & 0.5 & back-up: end \\
22 & LUA & AVA, AVE, AVD & rise & $-$9 & 1 spread & tail touch \\
23 & LUA & AVB, PVC & rise & 9 & 1 spread & tail touch \\
24 & ALM, AVM & LUA & rise & $-$50 & 1 spread & front touch: keeps the tail route quiet \\
25 & IL1 (6) & VB1-4, DB1-3 & rise & $-$100 & 1 spread & nose touch \\
26 & RIS & AVA, AVE, AVD & slow 1 s & $-$10 & 0.15 & fewer back-ups while full \\
27 & ADL & AVA, AVD & rise & 100 & 1 spread & scent of other worms \\
28 & AVL, DVB & VB10-11, VA11-12 & rise & 30 & 0 spreads & defecation (repeat of 3) \\
29 & AVL, DVB & DB6-7, DA8-9 & rise & $-$30 & 0 spreads & defecation (repeat of 4) \\
30 & CEPD & AVA, AVE, AVD & slow 1 s & $-$20 & 0.7 & fewer back-ups on food \\
31 & AVB & AVA, AVE, AVD & level & $-$14 & 0.2 & forward crawling holds back-ups off \\
32 & ADE & AVA, AVE, AVD & memory 60 s & 24 & 0.3 & search after food \\
33 & ADE & AVB, PVC & memory 60 s & $-$8 & 0.3 & search after food \\
34 & ASH & AVE & rise & 100 & 1 spread & harmful chemical \\
35 & FLP, OLQ (4) & AVE & rise & 200 & 1 spread & nose touch \\
36 & PLM, PVM & VD1-13 & rise & 60 & 1 spread & tail touch \\
37 & FLP, OLQ (4) & AVA, AVD & rise & 200 & 1 spread & nose touch \\
38 & LUA & AVB, PVC & slow 1 s & 60 & 0.2 & tail touch \\
39 & LUA & AVA, AVE, AVD & slow 1 s & $-$60 & 0.2 & tail touch \\
40 & ADE & AVB, PVC & slow 3 s & $-$20 & 0.4 & slowing on food \\
41 & AVA, AVE, AVD & DB1-3 & slow 2 s & 80 & 0.1 & turn after a back-up (not counted) \\
42 & AVA, AVE, AVD & DB1-3 & level & $-$80 & 0 & turn after a back-up (not counted) \\
\end{longtable}}

\section{Checks}\label{app:audit}

\textbf{Nothing else moves the worm.} Early versions produced some abilities with rules written in code, so we checked that none remain. The 16 old rules were replaced by code that stops the run if called, and none was called, on one seed with 32 worms each on a bare plate, on food and on food when full. All input to the cells came from the sources described here. On both tuning seeds, forcing every old switch off changed none of 1,510 recorded numbers. Switching off the monoamine layer as well as the mapped connections made little difference on three seeds. The network as selected moves at 0.08 mm/s, in tight circles.

\textbf{How the drive was measured.} The shares in section~\ref{sec:additions} come from version \ver{}, with 16 worms over 40 seconds, on three seeds on a bare plate and two on food. The currents counted are those from the lines, the synapses, the gap junctions, the cell's own feedback and its noise.

\textbf{How the removal test was read.} The removal test was run twice. The first version left a removed cell's gap junctions in place, and only 4 of 12 removals agreed with what we expected (ASE, AFD, BAG and the egg-laying cells). After seeing that, we wrote a second version that also cuts the gap junctions and lists in advance which other abilities may fall. Section~\ref{sec:removals} reports the second. For AVA and AVB we had allowed nearly every other ability to fall too, so those two rows say little beyond the ability named. ASH and the dopamine cells start several of our lines, which may explain their extra losses.

\textbf{How signals were compared.} For each of 141 neurons in those recordings, 24 model worms got a 1-second pulse into the same neuron four times, 30 seconds apart. We took the response of every other neuron as its mean output over the 10 seconds from the start of the pulse minus its mean over the 5 seconds before. For each stimulated neuron we ranked these responses against the mean real ones, using pairs with at least three recordings, and averaged the rank correlations. Fourteen of the 141 neurons did not respond to their own pulse in version \ver{} and are left out.

\textbf{How the turn was tested again.} The first test drew random stretches from the same plates and kept those with no back-up starting in the 25 s before or the 15 s after. On the 20 seeds 0.7 to 8\% of the draws were kept, and in those the heading changed by 47 degrees on average, against 82 across a back-up. The new test, on January 1, 2027, uses the moving body on a bare plate. The heading change runs from 2 s before the start of a back-up (tail first for at least 1 s) to 8.8 s after it. The comparison is the change over any other 10.8 s with no tail-first stretch of 0.5 s or more and with the network's back-up state off. Each worm gives one value, its median. On tuning seed 7001 both came to 85 degrees. We then wrote down the rule and ran seeds 7101 to 7105: 83, 87, 76, 75 and 87 degrees across a back-up, and 72, 75, 65, 90 and 68 without one. At most one seed of five at the mark of 1.5 was to mean that the turn is not shown. None reached it.

\section{Examples of movement}\label{app:movement}

\textbf{How the recordings were judged.} All come from tuning seed 7001. The 12 stimulus trials were judged before their scores were seen: six had been counted as back-ups and six had not. They were viewed from 1.5 s before the stimulus to 4 s after it, while the scorer reads 0.5 to 2.5 s after it. By eye the worm backs up in all 12: six do so clearly inside the scorer's window, and six are late, slow or folded. Measured inside the scorer's window, 11 of the 12 move tail first for at least 80\% of it and one, a tap, for 45\%. The six rejected trials show the backward wave in 0.25 to 0.30 of the window, where 0.33 is needed. The 12 turns were first sorted into large and small without seeing their angles, and 8 were sorted correctly. Three of the four misses were back-ups longer than the strip shown, and they fitted once drawn in full. The fourth lies next to the dividing line. One of the six worms that met food did not back up at all after leaving it. Later we recorded one worm on a fresh seed (7117), both drawn at random beforehand. Its first back-up of over 2 s lasted 12.7 s and changed its heading by 66 degrees. That is long for this model: a typical one in that recording lasts 4.4 s, and about 1 in 15 lasts 12 s or more.

\begin{figure}[h!]
\centering\includegraphics[width=.86\linewidth]{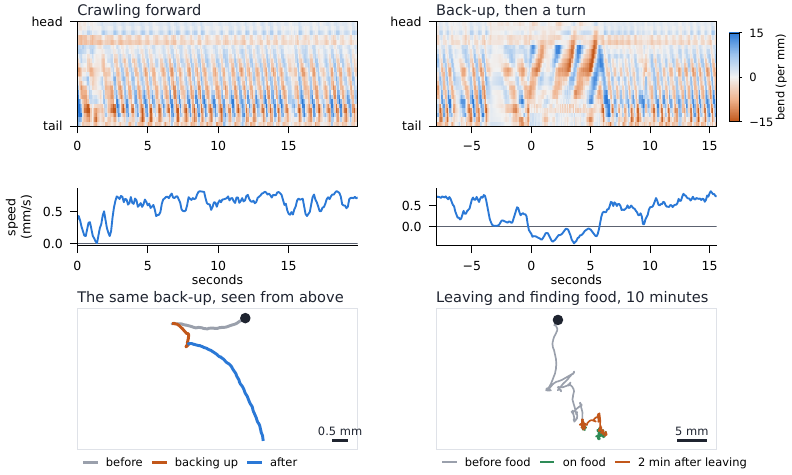}
\caption{Examples from the recordings of version \ver{} on tuning seed 7001. They were picked, not drawn at random. Top: bend along the body over time, with forward crawling on the left and a back-up at 0 s and the turn that followed it on the right. Over many back-ups the worm turns no more than at other times (section~\ref{sec:fails}). Below it, the speed along the body, negative when backing up. Bottom: the path of the body's center in that back-up, and in one 10-minute run on a plate with food, where green is time on food. The patch itself is not drawn. Black dots mark the start.}\label{fig:movement}
\end{figure}

Figure~\ref{fig:movement} shows a stretch of forward crawling, a back-up with a turn, and a run on a plate with food. The fast ripple in the forward stretch is the crawling wave, about 1.6 a second here. The speed shown is that of each moment, about 0.6 mm/s going forward, while the mark uses an average with slow moments and back-ups (section~\ref{sec:limits}).

\section{Changes since the first version}\label{app:changes}

The model is the same, version \ver{}. The first version of this paper was submitted to arXiv on December 31, 2026. This one corrects two things in it.

\textbf{The turn after a back-up is no longer counted} (section~\ref{sec:fails}). The marks met by averages over the seeds go from 17 to 16, the steady abilities from 15 to 14, and a single seed from 15 to 17 marks to 14 to 16. The same six seeds still meet every mark counted. With the connections zeroed, 10 abilities pass as before, now of 16. The turn is also out of the counts for the lines taken out, for one setting alone and for the first nose touch mark. No other ability changed.

\textbf{The comparison with brain recordings was run with one line.} By mistake, the runs behind the two scores of version \ver{}, 0.009 and 0.019, had loaded only one of the 42 lines. With all 42 they are 0.015 and $-$0.013 (section~\ref{sec:atlas}, table~\ref{tab:steps}), so the conclusion stands. No other test was affected. We also left out a sentence on a repaired copy of the model. The current readme gives 0.02 and $-$0.02, because it scores only 94 of the 141 neurons and holds back the rest for a later test.

\section{Further tables}\label{app:tables}

Table~\ref{tab:lines} counts the 16 abilities that we claim, on the plates that each group could affect. Salt and temperature were run only without all the lines and without the steering lines. The responses are read against the old sham, because these worms were never run without stimuli. A worm with lines removed can pass a mark that the full worm misses on that seed. Without any lines the backing part of speed could not be read and counts as failed. Both speed averages, at 0.006 mm/s or less, fail anyway.

\begin{table}[h!]
\caption{Real neurons removed, 5 seeds each.}\label{tab:removals}
\centering\footnotesize\setlength{\tabcolsep}{3pt}
\begin{tabular}{@{}>{\raggedright\arraybackslash}p{1.2in}>{\raggedright\arraybackslash}p{1.3in}>{\raggedright\arraybackslash}p{2.2in}>{\raggedright\arraybackslash}p{0.45in}@{}}
\toprule
Removed & Expected to fall & What we saw & Agrees \\
\midrule
ALM and AVM & Front touch & Falls by 0.66 to 0.73 & Yes \\
PLM & Tail touch & Falls by 0.27 & Yes \\
AVA & Back-up & Falls by 2.7 a minute & Yes \\
AVB & Forward speed & Falls by 0.15 mm/s (food plate, off food) & Yes \\
ASE & Salt & Falls & Yes \\
AWA and AWC & Food by smell & Falls by 0.21 to 0.35 & Yes \\
AFD & Temperature & Falls & Yes \\
BAG & CO2 & Falls & Yes \\
ADL, ASK and ASI & Scent of other worms & Falls & Yes \\
Egg-laying cells & Nothing (control) & Nothing falls & Yes \\
ASH & Nose touch, harmful chemical & Nose touch falls by 0.28. Harmful chemical falls by 0.19, not clearly above zero. Light lost on 4 of 5 seeds & No \\
Dopamine cells & Slowing on food, search & Both fall. Food by smell lost on 5 of 5 seeds & No \\
PLM and PVM & Tail touch & Falls. Front touch lost on 5 of 5 seeds & No \\
\bottomrule
\end{tabular}
\end{table}

\begin{table}[h!]
\caption{Our lines taken out, 3 seeds each. The line numbers are those of table~\ref{tab:fortytwo}. The counts are marks met on each seed, of 14 tested for all lines and for steering, and of 12 for the rest. An ability is listed as lost if it was lost on at least 2 of the 3 seeds.}\label{tab:lines}
\centering\footnotesize\setlength{\tabcolsep}{3pt}
\begin{tabular}{@{}>{\raggedright\arraybackslash}p{1.3in}>{\raggedright\arraybackslash}p{0.75in}>{\raggedright\arraybackslash}p{0.65in}>{\raggedright\arraybackslash}p{0.7in}>{\raggedright\arraybackslash}p{1.75in}@{}}
\toprule
Taken out & Lines & Marks met & With all lines & Lost \\
\midrule
All 42 lines & 1 to 42 & 1, 1, 1 & 12, 13, 13 & Nearly everything \\
Forward cells' push and hold & 17, 31 & 4, 4, 4 & 10, 11, 11 & Straight course, back-up, food by smell, harmful chemical, light, tap, speed \\
Steering lines & 5 to 8, 10 to 14 & 5, 5, 5 & 12, 13, 13 & Food by smell, salt, search, harmful chemical, temperature, light, tap, speed \\
Food memory and slowing & 30, 32, 33, 40 & 7, 9, 7 & 10, 11, 11 & Search, harmful chemical, speed \\
Back-up cells' hold and brake & 16, 20, 21 & 10, 9, 11 & 10, 11, 11 & Back-up, food by smell \\
Pulse at the end of a back-up & 41, 42 & 12, 11, 9 & 10, 11, 11 & None. These two lines were made for the turn \\
Tail lines through LUA & 22 to 24, 38, 39 & 10, 12, 11 & 10, 11, 11 & None by the count, but the tail response falls from about 0.25 above sham to 0.22 to 0.50 below it \\
\bottomrule
\end{tabular}
\end{table}

\begin{table}[h!]
\caption{The measures behind the two unsteady abilities and body touch over the 20 fresh seeds. The interval is for the mean. A seed can miss on more than one measure.}\label{tab:spread}
\centering\footnotesize\setlength{\tabcolsep}{3pt}
\begin{tabular}{@{}>{\raggedright\arraybackslash}p{2.3in}>{\raggedright\arraybackslash}p{0.8in}>{\raggedright\arraybackslash}p{0.95in}>{\raggedright\arraybackslash}p{0.65in}>{\raggedright\arraybackslash}p{0.5in}@{}}
\toprule
Measure & Mean (SD) & 95\% interval & Mark & Seeds short \\
\midrule
Nose touch: share of trials that back up & 0.548 (0.077) & 0.512 to 0.584 & 0.50 & 5 \\
Nose touch: above untouched worms & 0.436 (0.084) & 0.397 to 0.476 & 0.40 & 8 \\
Nose touch: above the network as selected & 0.548 (0.077) & 0.512 to 0.584 & 0.40 & 1 \\
Search: back-ups after leaving food over never fed & 1.54 (0.05) & 1.52 to 1.56 & 1.5 & 6 \\
Front touch: share of trials that back up & 0.783 (0.077) & 0.747 to 0.819 & 0.60 & 0 \\
Tail touch: speeds up, above untouched worms & 0.172 (0.059) & 0.145 to 0.200 & 0.20 & 13 \\
Tail touch: above the network as selected & 0.126 (0.133) & 0.064 to 0.188 & 0 & 3 \\
Tail touch: share of trials that wrongly back up & 0.056 (0.023) & 0.045 to 0.067 & at most 0.10 & 1 \\
\bottomrule
\end{tabular}
\end{table}

\begin{table}[h!]
\caption{Agreement with recordings of signals in real worm brains, step by step from the map to the model, on one seed (mean rank correlation over the stimulated neurons).}\label{tab:steps}
\centering\footnotesize\setlength{\tabcolsep}{3pt}
\begin{tabular}{@{}>{\raggedright\arraybackslash}p{3.3in}>{\raggedright\arraybackslash}p{0.8in}>{\raggedright\arraybackslash}p{1.1in}@{}}
\toprule
Step & Agreement & 95\% interval \\
\midrule
Contact counts from the map & 0.103 & 0.077 to 0.130 \\
Contact counts with our signs & 0.082 & 0.055 to 0.107 \\
Running network, no selected cell values, all synapses exciting & 0.023 & $-$0.001 to 0.048 \\
Running network, no selected cell values, with signs & 0.015 & $-$0.007 to 0.040 \\
Network as selected, without lines & 0.004 & $-$0.026 to 0.034 \\
Version 16, with the lines & 0.015 & $-$0.011 to 0.041 \\
\bottomrule
\end{tabular}
\end{table}

\end{document}